\documentclass[aps,prl,twocolumn,10pt,superscriptaddress]{revtex4-2}
\usepackage{mathrsfs}
\usepackage{bbm}
\usepackage{bm}
\usepackage{amsmath}
\usepackage{amssymb}
\usepackage{amsthm}
\usepackage{graphicx}

\usepackage{MnSymbol}
\usepackage{mathtools}
\usepackage{physics}
\usepackage{dsfont}

\makeatletter
\usepackage{hyperref}
\usepackage{color}
\definecolor{supcol}{RGB}{10,50,180}
\definecolor{eqcol}{RGB}{220,10,100}
\hypersetup{
	colorlinks,
	citecolor=supcol,
	linkcolor=eqcol,
	urlcolor=supcol
}

\allowdisplaybreaks

\DeclareMathOperator{\diag}{diag}

\newcommand{\msf}{\mathsf}

\newcommand{\sectionprl}[1]{{\em #1}\/---}

\newcommand{\nn}{\nonumber\\}

\newcommand{\Am}{\msf A}
\newcommand{\Bm}{\msf B}
\newcommand{\Cm}{\msf C}

\newcommand{\Tkin}{T^{\rm kin}}

\newcommand{\eq}{\mathrm{eq}}

\newcommand{\kb}{k_\mathrm{B}}

\renewcommand{\eqref}[1]{Eq.~(\ref{#1})}

\begin{document}
\title{Fundamental Limit on Cooling Underdamped Particles}

\author{Hiroyuki Odajima}
\email{hiroyuki.odajima@yukawa.kyoto-u.ac.jp}
\affiliation{Center for Gravitational Physics and Quantum Information, Yukawa Institute for Theoretical Physics, Kyoto University, Kitashirakawa Oiwakecho, Sakyo-ku, Kyoto 606-8502, Japan}

\author{Ryotaro Honma}
\email{ryotaro.honma@yukawa.kyoto-u.ac.jp}
\affiliation{Center for Gravitational Physics and Quantum Information, Yukawa Institute for Theoretical Physics, Kyoto University, Kitashirakawa Oiwakecho, Sakyo-ku, Kyoto 606-8502, Japan}

\author{Andreas Dechant}
\affiliation{Department of Physics, Kyoto University, Kitashirakawa Oiwakecho, Sakyo-ku, Kyoto 606-8502, Japan}

\author{Tan Van Vu}
\email{tan.vu@yukawa.kyoto-u.ac.jp}
\affiliation{Center for Gravitational Physics and Quantum Information, Yukawa Institute for Theoretical Physics, Kyoto University, Kitashirakawa Oiwakecho, Sakyo-ku, Kyoto 606-8502, Japan}

\date{\today}

\begin{abstract}
Nernst's unattainability principle states that absolute zero cannot be reached in finite time, but it leaves open whether absolute zero can be approached arbitrarily closely when unlimited time is available. We address this question for an underdamped Brownian particle cooled by finite-time control of the trap stiffness and of cold damping. We prove a no-go theorem: the final kinetic temperature is bounded from below by a positive fraction of the bath temperature that is set solely by the friction, the mass, and the maximal stiffness and cold damping, independently of both the operation time and the control protocol. Thus, temperatures below this threshold cannot be reached however long and however cleverly the particle is controlled, a limitation beyond the scope of Nernst's principle. We further show that the optimal stiffness protocol is of bang-bang type, whereas the optimal cold damping can contain a singular arc, and that the no-go theorem persists for non-Markovian baths. Our results identify the strength of the controls, rather than the operation time, as the essential resource for approaching absolute zero.
\end{abstract}


\maketitle

Cooling fluctuating systems is a central task across a broad range of physical platforms. In computing, bit initialization is essential \cite{landauerIrreversibilityHeatGeneration1961, proesmansOptimalFinitetimeBit2020a, proesmansFiniteTimeLandauerPrinciple2020b,zhenUniversalBoundEnergy2021,buffoniThirdLawThermodynamics2022, vanvuFiniteTimeQuantumLandauer2022, leeSpeedLimitHighly2022, vanvuThermodynamicUnificationOptimal2023b, johnsonBeatingThermalLimit2022,rolandiCollectiveAdvantages2023,liuOptimallyFastQubit2025}, and in sensing, cooling the sensor has been proposed as a route to enhanced precision \cite{gieselerThermalNonlinearitiesNanomechanical2013b, caoCoolingLowNoise2013, dechantFundamentalLimitsNonequilibrium2025b, odajimaMeasurementSpeedLimit2026, foglianoUltrasensitiveNanooptomechanicalForce2021, delicCoolingLevitatedNanoparticle2020}. The fundamental limits of cooling are governed by the third law of thermodynamics, most commonly formulated as Nernst's unattainability principle \cite{Nernst.1906}: \textit{absolute zero is unattainable by any finite-time operation.} This principle provides a \emph{necessary} condition for reaching absolute zero, namely, infinite time.

Recent advances in quantum and stochastic thermodynamics have refined this principle into quantitative statements about the resources required for cooling. For discrete systems, including quantum systems, reaching absolute zero has been shown to require diverging time, energy, reservoir size, or control complexity \cite{levyQuantumAbsorptionRefrigerator2012, reebImprovedLandauerPrinciple2014, masanesGeneralDerivationQuantification2017, wilmingThirdLawThermodynamics2017, scharlauQuantumHornsLemma2018, freitasCoolingAbsoluteZero2018, tarantoLandauerNernstWhat2023}, and trade-offs involving operation time, thermodynamic cost, and error \cite{tanvanvuTimeCostErrorTradeOffRelation2025, vuGeometricComplexityThermodynamics2026} as well as universal bounds on quantum refrigeration \cite{clivazUnifyingParadigmsQuantum2019} have been derived. In Langevin systems, nonconservative feedback damping, known as cold damping, lowers the effective temperature in a nonequilibrium steady state at a positive entropic cost \cite{milatzBrownianMotionElectrometers1953, milatzReductionBrownianMotion1953, manciniOptomechanicalCoolingMacroscopic1998, kimEntropyProductionBrownian2004b, kimFluctuationTheoremsMolecular2007b, munakataEntropyProductionFluctuation2012a, munakataFeedbackCoolingMeasurement2013b, seifertStochasticThermodynamicsFluctuation2012b, dechantPrecisionCostFeedback2025}, as exemplified by feedback cooling in optical systems \cite{delicCoolingLevitatedNanoparticle2020, cohadonCoolingMirrorRadiation1999, magriniRealtimeOptimalQuantum2021b, guoFeedbackCoolingRoom2019b}. With unbounded control, a Langevin particle can even be steered to any Gaussian state, and hence to an arbitrarily low temperature, in finite time \cite{chenOptimalSteeringLinear2016}. Physical controls, however, are always bounded: a trap has a maximal stiffness, and a feedback loop has a maximal gain. Can an arbitrarily low temperature still be reached by controlling the system appropriately for a sufficiently long time? In other words, is infinite time also \emph{sufficient}?

In this Letter, we address this question for an underdamped Brownian particle in a harmonic trap, a paradigmatic model of levitated nanoparticles and mechanical oscillators. We seek the finite-time protocol for the trap stiffness and cold damping that minimizes the kinetic temperature at the final time. Our central result is a no-go theorem: there exists a finite temperature, set solely by the friction, the mass, and the maximal stiffness and cold damping, below which the particle cannot be cooled, however long the operation lasts and whatever protocol is used. Hence, infinite time is not sufficient to reach absolute zero, a fact not implied by Nernst's principle. We further show that the optimal stiffness protocol is of bang-bang type, taking only its extremal values, whereas the optimal cold damping can contain a singular arc, on which it varies continuously. Finally, we show that the no-go theorem persists for non-Markovian baths with exponential memory. Although we focus on one-dimensional harmonic traps in this Letter, the no-go theorem extends to general potentials with bounded curvature and to multidimensional systems, as shown in the companion paper \cite{odajimainprep}.

\begin{figure*}
\includegraphics[width=1.0\textwidth]{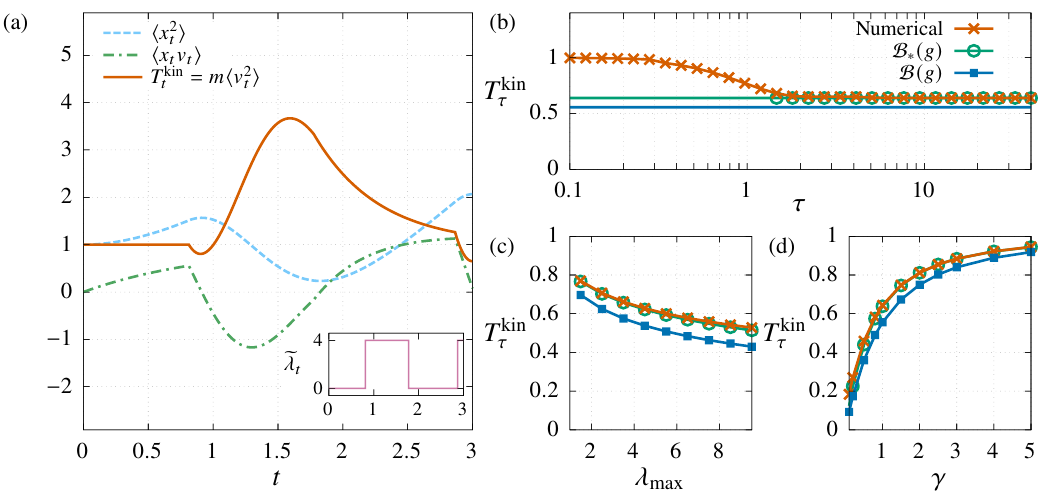}
\caption{Cooling by stiffness control. Unless stated otherwise, $\gamma=1$, $\lambda_{\max}=4$, $m=T=1$ (hence $g=1/2$), and $\tau=3$, and the particle starts in the equilibrium state with stiffness $\lambda_0=1$, i.e., $\vb{y}_0=(1,0,1)^\top$. (a) Second moments under the optimal protocol, obtained numerically with CasADi \cite{Andersson2019, casadi_software}. The inset shows the optimal protocol $\tilde{\lambda}_t$, which is indeed of bang-bang type. The position-velocity correlation $\ev*{x_t v_t}$ (green dash-dotted line) builds up just before the final switch to $\lambda_t = \lambda_{\max}$, after which the temperature drops rapidly. (b) Minimum final temperature (orange crosses) as a function of the operation time $\tau$ (logarithmic scale). It saturates at $0.638$ for large $\tau$ and never falls below the no-go bound $\mathcal{B}(g)=5/9\approx0.556$ of \eqref{no-go-thm} (blue squares). Orange circles show the optimal bound $\mathcal{B}_*(g)$ derived in Ref.~\cite{odajimainprep}, which gives the exact minimum for unlimited operation time. (c),(d) Minimum final temperature (orange crosses), $\mathcal{B}(g)$ (blue squares), and $\mathcal{B}_*(g)$ (green circles) as functions of (c) $\lambda_{\max}$ and (d) $\gamma$. The bound holds throughout and captures the parameter dependence of the minimum temperature.}
\label{fig-bang-bang}
\end{figure*}

\sectionprl{Setup}We begin with the simplest case, in which only the trap stiffness is controlled. Consider an underdamped particle of mass $m$ with position $x_t$ and velocity $v_t$ at time $t$, coupled to a heat bath at temperature $T$; we set the Boltzmann constant $\kb=1$ throughout. The particle is confined in a harmonic potential $U_t(x)=\lambda_t x^2/2$ with controllable stiffness $\lambda_t$, and its dynamics is described by
\begin{align}\label{1d-dynamics}
	\dot{x}_t = v_t, \quad m\dot{v}_t = -\partial_x U_t(x_t) - \gamma v_t + \sqrt{2\gamma T}\xi_t,
\end{align}
where $\gamma$ is the friction coefficient and $\xi_t$ is Gaussian white noise satisfying $\ev*{\xi_t}=0$ and $\ev*{\xi_t\xi_{t'}}=\delta(t-t')$.
The phase-space density $p_t(x,v)$ obeys the corresponding Fokker-Planck equation \cite{riskenFokkerPlanckEquationMethods1996, gardinerStochasticMethodsHandbook2009}
\begin{align}\label{1d-FPE}
	\dot{p}_t(x,v) &= \mathcal{L}_t p_t(x,v),\nn
	\mathcal{L}_t &\equiv -v\partial_x  + \frac{1}{m}\partial_v\qty(\lambda_t x + \gamma v + \frac{\gamma T}{m}\partial_v).
\end{align}
Since the force is conservative, the stationary solution of $\mathcal{L} p^\eq=0$ for fixed $\lambda>0$ is the Boltzmann distribution, an equilibrium state with vanishing probability current. We quantify the temperature of the particle by its kinetic temperature
\begin{equation}
	\Tkin_t \equiv m\ev{v_t^2},
\end{equation}
where $\ev*{\cdot}$ denotes the ensemble average. In equilibrium, $\Tkin_t=T$ for any stiffness; without time-dependent control, the particle therefore always relaxes back to the bath temperature.

We control the stiffness over a finite time $\tau$ so as to minimize the final temperature $\Tkin_\tau$. We make the crucial assumption that the stiffness is bounded, $0\le\lambda_t\le\lambda_{\max}$; apart from this bound, the protocol is arbitrary and may, in particular, be discontinuous. Such stiffness control is a standard tool of finite-time stochastic thermodynamics \cite{gueryodelinDrivingRapidlyWhile2023}: it has been used to minimize dissipation \cite{schmiedlOptimalFiniteTimeProcesses2007b, gomez-marinOptimalProtocolsMinimal2008, aurellOptimalProtocolsOptimal2011b}, to maximize power \cite{schmiedlEfficiencyMaximumPower2007}, and to accelerate equilibration \cite{martinezEngineeredSwiftEquilibration2016, chupeauEngineeredSwiftEquilibration2018, raynalShortcutsEquilibriumLevitated2023}, and it is implementable with optical traps \cite{martinezAdiabaticProcessesRealized2015, martinezEngineeredSwiftEquilibration2016, raynalShortcutsEquilibriumLevitated2023, krishnamurthyMicrometresizedHeatEngine2016}. Under bounded stiffness, optimal protocols that steer the particle between prescribed equilibrium states have been obtained \cite{plataOptimalWorkHarmonic2019, baldovinOptimalControlLevitated2025}. Here, in contrast, no target state is imposed, and our central question is whether the minimum final temperature can be made arbitrarily low, regardless of the control duration.

Since \eqref{1d-dynamics} is linear, the second moments obey closed equations: the covariance matrix $\Cm_t \equiv \ev*{(x_t, v_t)^\top(x_t,v_t)}$ evolves according to the Lyapunov equation \cite{riskenFokkerPlanckEquationMethods1996, gardinerStochasticMethodsHandbook2009}
\begin{equation}\label{1d-lyapunov}
	\dot{\Cm}_t = \Am_t\Cm_t + \Cm_t \Am_t^\top + \Bm,
\end{equation}
with
\begin{equation}
	\Am_t = \begin{pmatrix}
		0 & 1\\
		-\lambda_t/m & -\gamma/m
	\end{pmatrix},\qquad
	\Bm = \begin{pmatrix}
		0 & 0\\
		0 & 2\gamma T/m^2
	\end{pmatrix}.
\end{equation}
Since $\Tkin_t=m(\Cm_t)_{22}$, the cooling limit is determined by the solutions of the Lyapunov equation \eqref{1d-lyapunov}. One could also control the center of the trap (see, e.g., Ref.~\cite{schmiedlOptimalFiniteTimeProcesses2007b}); this, however, only shifts the mean of $(x_t,v_t)$, which leaves the covariance dynamics unchanged and can only add a non-negative term $m\ev*{v_t}^2$ to the kinetic temperature. We thus restrict ourselves to stiffness control.

\sectionprl{Optimal protocol for stiffness}We first determine the optimal protocol using Pontryagin's minimum principle \cite{kirkOptimalControlTheory1970}. Let $\vb{y}_t \equiv (\ev*{x_t^2}, \ev*{x_t v_t}, \ev*{v_t^2})^\top$ denote the vector of second moments, whose evolution $\dot{\vb y}_t$ is given by \eqref{1d-lyapunov}. Writing the final temperature as $\Tkin_\tau = \Tkin_0 + m\int_0^\tau\dot{y}_{3,t}\dd{t}$, minimizing $\Tkin_\tau$ amounts to minimizing the cost functional $\int_0^\tau\dot{y}_{3,t}\dd{t}$ over all second-moment trajectories on $[0,\tau]$. Pontryagin's principle provides necessary conditions for optimality in terms of the Hamiltonian (see Appendix A)
\begin{equation}\label{1d-hamiltonian}
	\mathcal{H}_t \equiv \dot{y}_{3,t} + \vb{q}_t^\top \dot{\vb{y}}_t,
\end{equation}
where $\vb{q}_t = (q_{1,t}, q_{2,t}, q_{3,t})^\top$ is the costate (i.e., the Lagrange multiplier) conjugate to $\vb y_t$. The optimal protocol $\tilde{\lambda}_t$ minimizes $\mathcal{H}_t$; since $\mathcal H_t$ is linear in $\lambda_t$, this yields
\begin{equation}\label{opt-lambda}
	\tilde{\lambda}_t = \begin{cases}
		\lambda_{\max} & \text{if}~s_t > 0,\\
		0 & \text{if}~s_t < 0,
	\end{cases}
\end{equation}
with the switching function $s_t \equiv q_{2, t}y_{1,t} + 2(1+q_{3, t})y_{2,t}$. In Appendix B, we show that $s_t$ cannot vanish on any time interval of nonzero length, i.e., the optimal stiffness protocol has no singular arc. This establishes that the optimal protocol is of \emph{bang-bang} type, taking only the extremal values,
\begin{equation}
	\tilde{\lambda}_t \in \{0, \lambda_{\max}\} \quad \text{for almost every } t,
\end{equation}
with switching governed by $s_t$. The numerical optimization in Fig.~\ref{fig-bang-bang}(a) (inset) confirms this structure. Bang-bang protocols also arise in time-optimal frictionless cooling of harmonic traps \cite{stefanatosFrictionlessAtomCooling2010, hoffmannTimeoptimalControlsFrictionless2011} and in time-optimal control of the bath temperature \cite{patronThermalBrachistochroneHarmonically2022}.

The second moments in Fig.~\ref{fig-bang-bang}(a) reveal the underlying cooling mechanism. The trap acts on the velocity only through the term $-2\lambda_t\ev*{x_tv_t}/m$ in $\dd{\ev*{v_t^2}}/\dd{t}$ [see \eqref{moment-eq-m}]: when position and velocity are positively correlated, i.e., when the particle typically moves away from the trap center, the restoring force decelerates it. Since $\ev*{x_tv_t}=0$ in equilibrium, the optimal protocol first lets the particle evolve freely ($\lambda_t=0$) to build up a positive correlation and then abruptly switches the stiffness to $\lambda_{\max}$, converting this correlation into a reduction of the kinetic temperature. The optimal protocol thus prepares a nonequilibrium state with strong position-velocity correlations and then acts on the position, the only degree of freedom directly accessible to the control. This mechanism is reminiscent of delta-kick cooling of atomic gases \cite{ammannDeltaKickCooling1997} and of parametric feedback cooling of levitated nanoparticles, which raises the stiffness while the particle moves outward \cite{gieselerSubkelvinParametricFeedback2012}; stiffness switching has also been used to squeeze thermal states \cite{rashidExperimentalRealizationThermal2016}.

\sectionprl{No-go theorem for cooling}We next address how low $\Tkin_{\tau}$ can be when the operation time is unlimited. For simplicity, we assume throughout this Letter that the particle is initially in equilibrium at stiffness $\lambda_0\le\lambda_{\max}$; a generalization to arbitrary initial states is presented in Ref.~\cite{odajimainprep}. Our central result is the following no-go theorem for cooling (see Appendix D for the proof): any protocol with $0\le\lambda_t\le\lambda_{\max}$ satisfies, for any operation time $\tau$,
\begin{align}\label{no-go-thm}
	\frac{\Tkin_\tau}{T} &\geq\mathcal{B}(g)\equiv\frac{g(g+2)}{(g+1)^2},
\end{align}
where $g \equiv \gamma/\sqrt{m\lambda_{\max}}$ is the ratio of the damping rate $\gamma/m$ to the maximal trap frequency $\sqrt{\lambda_{\max}/m}$, i.e., the inverse quality factor of the stiffest trap. Crucially, the bound $\mathcal{B}(g)$ is independent of both the operation time and the protocol. Hence, temperatures below $\mathcal{B}(g)T$ can never be reached, however long and however cleverly the particle is controlled. This answers in the negative the question raised by Nernst's unattainability principle: the temperature cannot be lowered indefinitely simply by operating for longer.

Since $\lambda_{\max}$ is the maximal curvature of the potential, \eqref{no-go-thm} identifies this curvature as the control resource that sets the cooling limit. This suggests that the limit is governed by the maximal curvature rather than by the specific form of the potential. Indeed, the no-go theorem is not restricted to harmonic traps: in the companion paper \cite{odajimainprep}, we prove an analogous no-go theorem for general potentials with bounded curvature and extend it to multidimensional systems.

Figures~\ref{fig-bang-bang}(b)--\ref{fig-bang-bang}(d) confirm the no-go theorem numerically.
As $\tau$ increases, the minimum final temperature saturates at a value above $\mathcal{B}(g)T$ [Fig.~\ref{fig-bang-bang}(b)]. Its dependence on $\lambda_{\max}$ and $\gamma$, computed using the bang-bang structure established above, is well captured by $\mathcal{B}(g)$ [Figs.~\ref{fig-bang-bang}(c) and \ref{fig-bang-bang}(d)].
Moreover, in Ref.~\cite{odajimainprep} we derive the optimal bound $\mathcal{B}_*(g)\ge\mathcal{B}(g)$, which is tight in the sense that $\inf_{\tau}\inf_{\{\lambda_t\}}\Tkin_\tau/T=\mathcal{B}_*(g)$; that is, it gives the exact cooling limit for unlimited operation time, in agreement with the numerical results in Fig.~\ref{fig-bang-bang}. Its expression, however, is more involved than the simple closed form of $\mathcal{B}(g)$.

At fixed friction and mass, the lower bound in \eqref{no-go-thm} vanishes only in the limit of an infinitely stiff trap, $\lim_{\lambda_{\max}\to\infty}\mathcal{B}(g)=0$. Thus, operation time, the resource emphasized by Nernst's principle, is not by itself sufficient to approach absolute zero; an unbounded curvature is required. Physically, the limit stems from the persistent coupling to the heat bath, which continually reheats the particle and cannot be compensated for by operation time alone. Consistently, $\mathcal{B}(g)$ also vanishes for $\gamma\to 0$, where the particle decouples from the bath and its dynamics becomes deterministic, so that the control can squeeze the velocity distribution without the particle being reheated. As long as the curvature of the confining potential is bounded, dissipation thus imposes a temperature floor that no amount of operation time can overcome.

\sectionprl{Systems with cold damping}We now add cold damping, the standard tool of feedback cooling, to the stiffness control:
\begin{align}\label{dyn-fb}
	\dot{x}_t = v_t,\quad
	m\dot{v}_t = -\lambda_t x_t - (\gamma + \gamma^{\rm cd}_t)v_t + \sqrt{2\gamma T}\xi_t,
\end{align}
where $\gamma^{\rm cd}_t$ is the cold-damping coefficient, whose time dependence can be engineered experimentally \cite{rademacherNonequilibriumControlThermal2022}. We assume ideal feedback, i.e., the velocity is measured without error and the feedback force is applied without delay, and we bound both controls: $0\le\lambda_t\le\lambda_{\max}$ and $0\le\gamma^{\rm cd}_t\le\gamma^{\rm cd}_{\max}$. For constant $\gamma^{\rm cd}$, the nonconservative feedback drives the particle into a nonequilibrium steady state with $\Tkin=\gamma T/(\gamma+\gamma^{\rm cd})< T$, the conventional limit of feedback cooling.

\begin{figure}
\centering
\includegraphics[width=0.5\textwidth]{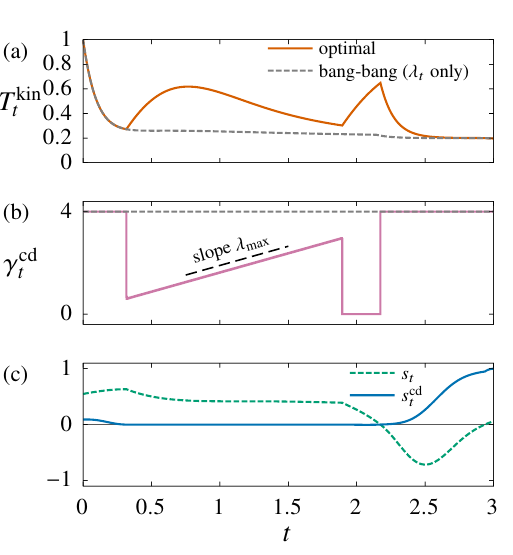}
\caption{Cooling with controllable stiffness and cold damping for $\gamma = 1$, $\lambda_{\max} = 1.5$, $\gamma^{\rm cd}_{\max} = 4$, $m=T=1$, and $\tau = 3$, starting from the same equilibrium state as in Fig.~\ref{fig-bang-bang}. (a) Effective temperature under the optimal protocol (solid orange line), which reaches $\Tkin_\tau = 0.19687$, and under the optimal bang-bang stiffness protocol with fixed cold damping $\gamma^{\rm cd}_t = \gamma^{\rm cd}_{\max}$ (dashed gray line), which reaches $\Tkin_\tau = 0.19732$. Both lie above the bound $\mathcal{B}^{\rm cd}\approx0.19226$ of \eqref{no-go-thm-fb} and below the steady-state value $\gamma T/(\gamma+\gamma^{\rm cd}_{\max})=0.2$. (b) Corresponding cold-damping protocols. The optimal protocol (solid pink line) is not of bang-bang type: on the singular arc, $\tilde\gamma^{\rm cd}_t$ increases linearly with slope $\lambda_{\max}$ (dashed gray line), as predicted by \eqref{sing-gam}. (c) Switching functions $s_t$ and $s^{\rm cd}_t$; $s^{\rm cd}_t$ vanishes over a finite interval, signaling the singular arc.}
    \label{fig-feedback-cmp}
\end{figure}

Applying Pontryagin's principle, we obtain optimality conditions analogous to \eqref{opt-lambda} (see Appendix A):
\begin{align}\label{fb-bang-bang-lambda}
	\tilde{\lambda}_t = \begin{cases}
		\lambda_{\max} & \text{if}~s_t > 0,\\
		0 & \text{if}~s_t < 0,
	\end{cases}~\text{and}~\tilde{\gamma}^{\rm cd}_t = \begin{cases}
		\gamma^{\rm cd}_{\max} & \text{if}~s^{\rm cd}_t > 0,\\
		0 & \text{if}~s^{\rm cd}_t < 0.
	\end{cases}
\end{align}
Here, $s_t$ has the same functional form as in \eqref{opt-lambda}, and $s^{\rm cd}_t \equiv q_{2,t}y_{2,t} + 2(1+q_{3,t})y_{3,t}$. The stiffness protocol remains bang-bang, since $s_t$ still cannot vanish on any interval of nonzero length (Appendix B). Surprisingly, this is not the case for cold damping: $s^{\rm cd}_t = 0$ can hold on an interval of nonzero length, known as a singular arc in optimal control theory \cite{kirkOptimalControlTheory1970}, on which \eqref{fb-bang-bang-lambda} does not determine $\tilde\gamma^{\rm cd}_t$. Instead, we find that on a singular arc the optimal cold damping grows at a rate set by the stiffness (see Appendix C),
\begin{equation}\label{sing-gam}
    \dot{\tilde{\gamma}}^{\rm cd}_t = \tilde{\lambda}_t,
\end{equation}
so that $\tilde\gamma^{\rm cd}_t$ is piecewise linear with slope $0$ or $\lambda_{\max}$. Figure~\ref{fig-feedback-cmp}(b) confirms this structure numerically.

The no-go theorem persists in the presence of cold damping:
\begin{equation}\label{no-go-thm-fb}
	\frac{\Tkin_\tau}{T} \geq \mathcal{B}^{\rm cd}(g,g^{\rm cd})\equiv\frac{g(g+g^{\rm cd}+2)}{(g+g^{\rm cd}+1)^2},
\end{equation}
where $g^{\rm cd}\equiv\gamma_{\max}^{\rm cd}/\sqrt{m\lambda_{\max}}$. As before, the bound is independent of the operation time. It reduces to $\mathcal{B}(g)$ for $\gamma^{\rm cd}_{\max}\to0$ and vanishes for $\gamma^{\rm cd}_{\max}\to\infty$, consistent with the steady-state temperature $\gamma T/(\gamma+\gamma^{\rm cd})$. Notably, $\mathcal B^{\rm cd}$ lies strictly below the steady-state value $g/(g+g^{\rm cd})$ obtained with constant maximal cold damping, leaving room for time-dependent protocols to outperform conventional feedback cooling, analogous to the advantage of time-dependent control over steady-state sideband cooling of resonators \cite{wangUltraefficientCoolingResonators2011}. Indeed, both protocols in Fig.~\ref{fig-feedback-cmp} cool slightly below this steady-state value, mainly through the modulation of the stiffness.

\sectionprl{Non-Markovian systems}Finally, we show that the no-go theorem is not an artifact of the Markovian approximation. As the non-Markovian counterpart of \eqref{1d-dynamics}, we consider a generalized Langevin equation with an exponential memory kernel \cite{riskenFokkerPlanckEquationMethods1996}:
\begin{align}\label{1d-nm-dynamics}
	\dot{x}_t = v_t,~
	m\dot{v}_t = -\lambda_t x_t - \int_0^t\frac{\gamma}{\tau_c}e^{-(t-t')/\tau_c}v_{t'}\dd{t'} + R_t,
\end{align}
where the colored noise $R_t$ satisfies the fluctuation--dissipation relation $\ev*{R_t R_{t'}}= (\gamma T/\tau_c)e^{-|t-t'|/\tau_c}$, and $\tau_c$ is the memory time of the bath. The Markovian dynamics \eqref{1d-dynamics} is recovered in the limit $\tau_c\to0$. Introducing the total bath force $z_t \equiv -\int_0^t(\gamma/\tau_c)e^{-(t-t')/\tau_c}v_{t'}\dd{t'} + R_t$ as an auxiliary variable, \eqref{1d-nm-dynamics} can be mapped onto the Markovian dynamics \cite{riskenFokkerPlanckEquationMethods1996,funo2026hierarchyentropyproductionthermodynamic}
\begin{equation}
\begin{gathered}
	\dot{x}_t = v_t,~m\dot{v}_t = -\lambda_t x_t + z_t,\\
	\tau_c\dot{z}_t = -\gamma v_t - z_t + \sqrt{2\gamma T}\xi_t,
\end{gathered}
\label{embd-dyn}
\end{equation}
where $\xi_t$ is Gaussian white noise with $\ev*{\xi_t\xi_{t'}} = \delta(t-t')$. As before, we impose $0\le\lambda_t\le\lambda_{\max}$. Since \eqref{embd-dyn} is again linear, the same analysis applies: the optimal protocol is of bang-bang type for almost every $t$, and the no-go theorem takes the form \cite{odajimainprep}
\begin{equation}\label{nm-no-go}
	\frac{\Tkin_\tau}{T} \geq \mathcal{B}^{\rm NM}(g, \theta) \equiv \frac{4g(1+\theta)(\theta + g + 2)}{[\theta^2 + (g + 2)\theta+ 2(g+1)]^2},
\end{equation}
where $\theta \equiv\tau_c\sqrt{\lambda_{\max}/m}$ is the memory time in units of the inverse maximal trap frequency. In the Markovian limit $\theta\to 0$, $\mathcal{B}^{\rm NM}(g, \theta)$ reduces to $\mathcal{B}(g)$, whereas it vanishes in the frozen limit $\theta\to\infty$, in which the bath responds too slowly to act on the particle, so that both friction and noise vanish and the dynamics becomes deterministic. Hence, the no-go theorem holds beyond Markovian dynamics, for baths with colored noise.

\sectionprl{Summary and outlook}We have shown that infinite operation time is not sufficient to cool an underdamped particle to absolute zero: with bounded stiffness and cold damping, the final kinetic temperature obeys a lower bound that is independent of both the operation time and the protocol, a fundamental cooling limit beyond the scope of Nernst's unattainability principle. The optimal stiffness protocol is of bang-bang type, whereas the optimal cold damping can contain a singular arc. The no-go theorem persists for non-Markovian baths and, as shown in the companion paper \cite{odajimainprep}, extends to general potentials with bounded curvature and to multidimensional systems.

Beyond these classical settings, a natural next step is to incorporate quantum effects. Since underdamped oscillators of the type considered here have been cooled close to their motional quantum ground state \cite{delicCoolingLevitatedNanoparticle2020, guoFeedbackCoolingRoom2019b}, it is important to clarify the temperature regime in which quantum effects become relevant and to derive cooling limits for fully quantum dynamics.

\sectionprl{Acknowledgments}The authors thank Keiji Saito and Mario A.~Ciampini for fruitful discussions.
H.O. also thanks Yue Liu for valuable comments.
Claude Opus 5.5 was used to write the numerical code, to verify the analytical calculations, and to polish the language of the manuscript. The authors reviewed and verified all outputs and take full responsibility for the content of this Letter.
This work was supported by JSPS KAKENHI Grants No.~JP23K13032, No.~JP26K00019, No.~JP26K00022, and No.~JP26H02015.
A.D.~was supported by JSPS KAKENHI Grants No.~JP24H00833 and No.~JP25K00926, and the V2K Strategic Partnership Grant between University of Vienna and Kyoto University.

\sectionprl{Data availability}
The data and code that support the findings of this Letter are available from the authors upon reasonable request.

\bibliography{cooling_main2.bib}


\onecolumngrid
\begin{center}
    \textbf{End Matter}
\end{center}
\twocolumngrid

\sectionprl{Appendix A: Derivation of the optimality conditions}We derive the optimality conditions for the dynamics with cold damping~(\ref{dyn-fb}); setting $\gamma^{\rm cd}_t=0$ recovers the stiffness-only case. The second moments $\vb y_t=(y_{1,t},y_{2,t},y_{3,t})^\top\equiv(\ev*{x_t^2},\ev*{x_tv_t},\ev*{v_t^2})^\top$ obey
\begin{equation}\label{moment-eq-m}
    \begin{aligned}
        \dot y_{1,t} &= 2y_{2,t},\\
        \dot y_{2,t} &= -\frac{\lambda_t}{m}y_{1,t}-\frac{\gamma+\gamma^{\rm cd}_t}{m}y_{2,t}+y_{3,t},\\
        \dot y_{3,t} &= -\frac{2\lambda_t}{m}y_{2,t}-\frac{2(\gamma+\gamma^{\rm cd}_t)}{m}y_{3,t}+\frac{2\gamma T}{m^2}.
    \end{aligned}
\end{equation}
Since $\Tkin_\tau = \Tkin_0 + m\int_0^\tau\dot{y}_{3,t}\dd{t}$, minimizing $\Tkin_\tau$ is equivalent to minimizing the cost functional $\int_0^\tau\dot{y}_{3,t}\dd{t}$.
According to Pontryagin's principle \cite{kirkOptimalControlTheory1970}, the optimal protocol $(\tilde\lambda_t,\tilde\gamma^{\rm cd}_t)$ and the corresponding trajectories $\tilde{\vb y}_t$ and $\tilde{\vb q}_t$ satisfy
\begin{equation}\label{pont-lambda}
\begin{gathered}
	\dot{\tilde{\vb y}}_t= \frac{\partial\mathcal{H}_t}{\partial\vb q},\quad\dot{\tilde{\vb q}}_t = -\frac{\partial\mathcal{H}_t}{\partial\vb y},\quad \tilde{\vb y}_0 = \vb{y}_0,\quad \tilde{\vb{q}}_\tau = \vb*{0},\\ 
	(\tilde{\lambda}_t, \tilde{\gamma}^{\rm cd}_t)=\operatorname*{argmin}_{0\le \lambda_t\le \lambda_{\max},~0\le \gamma_t^{\rm cd}\le\gamma^{\rm cd}_{\max}}\mathcal{H}_t,
\end{gathered}
\end{equation}
where $\mathcal{H}_t$ is defined in \eqref{1d-hamiltonian} and the tilde denotes quantities along the optimal trajectory. Since $\mathcal H_t$ does not depend explicitly on time, it is moreover constant along the optimal trajectory. In what follows, we drop the tildes for notational simplicity. Explicitly, the Hamiltonian can be written as
\begin{equation}
    \mathcal{H}_t = -\frac{\lambda_t}{m}s_t - \frac{\gamma^{\rm cd}_t}{m}s^{\rm cd}_t + h_t ,
\end{equation}
with the switching functions
\begin{align}
    s_t &\equiv q_{2, t}y_{1, t} + 2(1+q_{3, t})y_{2, t},\nn
    s_t^{\rm cd} &\equiv q_{2,t}y_{2, t} + 2(1+q_{3, t})y_{3, t},
\end{align}
and the control-independent part
\begin{align}
    h_t &\equiv 2q_{1, t}y_{2, t}
    + q_{2, t}\qty(y_{3, t}-\frac{\gamma}{m} y_{2, t})\nn
    &\quad+ (1+q_{3, t})\qty(\frac{2\gamma T}{m^2}-\frac{2\gamma}{m} y_{3, t}).
\end{align}
The costate equations read
\begin{equation}\label{costate-m}
    \begin{aligned}
        \dot{q}_{1,t} &= \frac{\lambda_t}{m}q_{2,t},\\
        \dot{q}_{2,t} &= -2q_{1,t}+\frac{\gamma+\gamma^{\rm cd}_t}{m}q_{2,t}+\frac{2\lambda_t}{m}(1+q_{3,t}),\\
        \dot{q}_{3,t} &= -q_{2,t}+\frac{2(\gamma+\gamma^{\rm cd}_t)}{m}(1+q_{3,t}).
    \end{aligned}
\end{equation}
Since $m>0$ and $\mathcal H_t$ is linear in both controls, the minimization in \eqref{pont-lambda} yields \eqref{fb-bang-bang-lambda}, which reduces to \eqref{opt-lambda} for $\gamma^{\rm cd}_t = 0$.

\sectionprl{Appendix B: Absence of singular arcs in the stiffness protocol}We show that $s_t$ cannot vanish on any time interval of nonzero length, with or without cold damping. Define $\Gamma_t\equiv\gamma+\gamma^{\rm cd}_t$ and $w_t\equiv -q_{1,t}y_{1,t} + (1+q_{3,t})y_{3,t}$. A direct calculation using Eqs.~(\ref{moment-eq-m}) and (\ref{costate-m}) gives
\begin{align}
    \dot{s}_t &= \frac{\Gamma_t}{m} s_t + 2w_t,\label{sdot}\\
    \dot{w}_t &= -\frac{\lambda_t}{m}s_t-2q_{1, t}y_{2, t}-q_{2, t}y_{3, t}+\frac{2\gamma T}{m^2}(1+q_{3, t}).\label{wdot}
\end{align}
Suppose that $s_t=0$ on an interval $(t_1, t_2)\subset[0, \tau]$. Then, Eqs.~(\ref{sdot}) and (\ref{wdot}) imply $w_t=\dot w_t=0$, i.e., for all $t\in(t_1, t_2)$,
\begin{align}
    0 &= q_{2, t} y_{1, t} + 2(1+q_{3, t})y_{2, t},\nn
    0 &= - q_{1, t}y_{1, t} + (1+q_{3, t})y_{3, t} ,\nn
    0 &= -2q_{1, t}y_{2, t}-q_{2, t}y_{3, t}+\frac{2\gamma T}{m^2}(1+q_{3, t}).\label{sing-conds}
\end{align}
Since $y_{1,t}=\ev*{x_t^2}>0$, the first two conditions give
\begin{equation}
    q_{1, t} = \frac{(1+q_{3, t})y_{3, t}}{y_{1, t}}, \quad q_{2, t} = -\frac{2(1+q_{3, t})y_{2, t}}{y_{1, t}}.
\end{equation}
Substituting these into the third condition yields $(2\gamma T/m^2)(1+q_{3,t})=0$, i.e., $q_{3, t} = -1$, and hence $q_{1, t} = q_{2, t} = 0$.
However, $\vb q=(0,0,-1)^\top$ is a fixed point of the linear costate equations~(\ref{costate-m}) for any protocol. By uniqueness of their solution, $\vb{q}_t = (0,0,-1)^\top$ for all $t\in[0,\tau]$, which contradicts the terminal condition $\vb{q}_\tau = \vb* 0$. Therefore, $s_t$ cannot vanish on any interval of nonzero length.

\sectionprl{Appendix C: Singular arc of cold damping}On a singular arc, $s^{\rm cd}_t$ and its first two time derivatives vanish. Using Eqs.~(\ref{moment-eq-m}) and (\ref{costate-m}), and noting that $\lambda_t$ is piecewise constant, we obtain, with $Q_t\equiv 1+q_{3,t}$ and $\Gamma_t$ and $w_t$ as in Appendix B,
\begin{align}
    s_t^{\rm cd} &= q_{2,t}y_{2, t} + 2Q_ty_{3, t} =0,\label{cd-0}\\
    \dot{s}^{\rm cd}_t &= -2q_{1, t}y_{2, t}-q_{2, t}y_{3, t} -\frac{\lambda_t}{m}s_t +\frac{4\gamma T}{m^2}Q_t=0,\label{dcd-0}\\
    \ddot{s}^{\rm cd}_t &= -\frac{4\lambda_t}{m}w_t -\frac{6\gamma T}{m^2}q_{2, t}\nn\label{ddcd-0}
     &\quad+\frac{\Gamma_t}{m}\qty[ 2q_{1, t}y_{2, t}+q_{2, t}y_{3, t} -\frac{\lambda_t}{m}s_t + \frac{8\gamma T}{m^2}Q_t]=0.
\end{align}
Since $\Gamma_t$ enters \eqref{ddcd-0} linearly, this condition determines the singular control. To solve it, note that $D_t\equiv q_{2,t}^2-4q_{1,t}Q_t$ obeys $\dot D_t=(2\Gamma_t/m)D_t$ by \eqref{costate-m}, and $D_\tau=0$ because $\vb q_\tau=\vb* 0$. Hence, $D_t=0$, i.e., $q_{1,t}=q_{2,t}^2/(4Q_t)$, for all $t$. Here, $Q_t\neq0$ on the arc, since $Q_t=0$ would imply $q_{2,t}=0$ by $D_t=0$ and hence $s_t=0$, which is excluded by Appendix B. Combining $D_t=0$ with \eqref{cd-0} gives $2q_{1,t}y_{2,t}+q_{2,t}y_{3,t}=0$ and $w_t=-q_{2,t}s_t/(4Q_t)$. Equation~(\ref{dcd-0}) then reduces to $\lambda_ts_t/m=4\gamma TQ_t/m^2$, and substituting these relations into \eqref{ddcd-0} yields $(4\gamma T/m^2)(\Gamma_tQ_t/m-q_{2,t}/2)=0$, i.e.,
\begin{equation}\label{sing-cd}
    \gamma + \tilde\gamma^{\rm cd}_t = \frac{mq_{2, t}}{2(1+q_{3, t})}.
\end{equation}
Differentiating \eqref{sing-cd} with respect to $t$ and using \eqref{costate-m} together with $D_t=0$, we obtain $\dot{\tilde\gamma}^{\rm cd}_t = \tilde\lambda_t$, which is \eqref{sing-gam}.

\sectionprl{Appendix D: Proof of \eqref{no-go-thm}}We introduce the dimensionless variables
\begin{equation}
    X \equiv \sqrt{\frac{\lambda_{\max}}{T}}x,~ V \equiv\sqrt{\frac{m}{T}}v,~ \sigma \equiv \omega t,~u_\sigma\equiv\frac{\lambda_{\sigma/\omega}}{\lambda_{\max}},
\end{equation}
where $\omega \equiv \sqrt{\lambda_{\max}/m}$, so that $0\le u_\sigma\le 1$. Equation~(\ref{1d-dynamics}) then becomes
\begin{equation}
    \frac{\dd{X_\sigma}}{\dd{\sigma}} = V_\sigma, \quad \frac{\dd{V_\sigma}}{\dd{\sigma}} = -u_\sigma X_\sigma-gV_\sigma + \sqrt{2g}\hat\xi_\sigma,\label{1d-dimless-eq}
\end{equation}
where $\hat\xi_\sigma\equiv\omega^{-1/2}\xi_{\sigma/\omega}$ is Gaussian white noise of unit intensity in $\sigma$. The covariance matrix $\hat\Cm_\sigma$ of $(X_\sigma,V_\sigma)$ obeys
\begin{equation}
    \frac{\dd{\hat\Cm_\sigma}}{\dd{\sigma}} =\hat\Am_{u_\sigma}\hat\Cm_\sigma + \hat\Cm_\sigma\hat\Am_{u_\sigma}^\top + \hat\Bm,~~
    \hat\Am_{u} \equiv\begin{pmatrix}
        0 & 1\\
        -u & -g
    \end{pmatrix},\label{dimless-lyapunov}
\end{equation}
with $\hat\Bm \equiv \diag(0,2g)$, whose solution reads
\begin{equation}
    \begin{aligned}
    \hat\Cm_{\omega\tau} &= \Psi(\omega\tau, 0)\hat\Cm_0\Psi(\omega\tau, 0)^\top\\
    &\quad+ \int_0^{\omega\tau} \Psi(\omega\tau, \sigma)\hat\Bm\Psi(\omega\tau, \sigma)^\top\dd{\sigma},
    \end{aligned}\label{lyap-sol}
\end{equation}
where the propagator satisfies $\partial_\sigma\Psi(\sigma, \sigma_0) = \hat\Am_{u_\sigma}\Psi(\sigma, \sigma_0)$ and $\Psi(\sigma_0, \sigma_0) = \mathds{I}$.

To express $\Tkin_\tau/T=(\hat{\Cm}_{\omega\tau})_{22}$ as a cost functional, we introduce, for an arbitrary initial vector $\vb r_0\in\mathbb{R}^2$, the adjoint vector $\vb r_\sigma\equiv\Psi(\omega\tau,\omega\tau-\sigma)^\top\vb r_0=(a_\sigma,b_\sigma)^\top$. It obeys
\begin{equation}\label{adjoint-eq}
    \frac{\dd{a_\sigma}}{\dd{\sigma}} = -\bar u_\sigma b_\sigma, \quad \frac{\dd{b_\sigma}}{\dd{\sigma}} = a_\sigma - g b_\sigma,
\end{equation}
with the time-reversed protocol $\bar u_\sigma\equiv u_{\omega\tau-\sigma}\in[0,1]$. Defining $G({\vb r})\equiv{\vb r}^\top\hat{\Cm}_0{\vb r}$ and
\begin{equation}\label{Tkin-dimless}
    \mathcal{J}(\bar u; {\vb r}_0)\equiv G({\vb r}_{\omega\tau})+ 2g\int_0^{\omega\tau} b_\sigma^2\dd{\sigma},
\end{equation}
we find from \eqref{lyap-sol} that $\Tkin_\tau/T=\mathcal{J}(\bar u;\vb e_2)$, with $\vb e_2\equiv(0,1)^\top$.

To bound $\mathcal{J}$, we compare it with the quadratic function $\mathcal{V}({\vb r})\equiv{\vb r}^\top\msf{K}{\vb r}$, where
\begin{equation}\label{K-def}
    \msf{K} \equiv \frac{g}{(g+1)^2}\begin{pmatrix}
        2 & 1\\
        1 & g + 2
    \end{pmatrix}.
\end{equation}
Along any solution of \eqref{adjoint-eq}, $\mathcal{V}$ evolves as
\begin{equation}\label{V-evol}
    \frac{\dd{\mathcal{V}({\vb r}_\sigma)}}{\dd{\sigma}} + 2gb_\sigma^2 = H_{\bar u_\sigma}(a_\sigma,b_\sigma),
\end{equation}
where $H_\kappa(a, b)\equiv 2gb^2 - \kappa b\partial_a\mathcal{V}+ (a-gb)\partial_b\mathcal{V}$. Since $H_\kappa$ is affine in $\kappa$, it is a convex combination $H_\kappa=(1-\kappa)H_0+\kappa H_1$ of its values at the extremal controls, for which a direct calculation gives
\begin{equation}\label{H01}
    H_0(a,b)=\frac{2g(a+b)^2}{(g+1)^2},\quad H_1(a,b)=\frac{2ga^2}{(g+1)^2}.
\end{equation}
Hence, $H_\kappa\geq0$ for all $0\le\kappa\le1$, and integrating \eqref{V-evol} over $[0,\omega\tau]$ yields
\begin{equation}\label{uni-bound}
    \mathcal{J}(\bar u; {\vb r}_0)-\mathcal{V}({\vb r}_0)\geq (G-\mathcal{V})({\vb r}_{\omega\tau})
\end{equation}
for any protocol and any initial covariance $\hat{\Cm}_0$. For the equilibrium initial state with stiffness $\lambda_0\le\lambda_{\max}$, the right-hand side is non-negative. Indeed, $\hat{\Cm}_0=\diag(\lambda_{\max}/\lambda_0,1)\geq\mathbb{I}$, while
\begin{equation}
    \mathbb{I}-\msf{K} = \frac{1}{(g+1)^2}\begin{pmatrix}
        1+g^2 & -g\\
        -g & 1
    \end{pmatrix} \succ 0,
\end{equation}
so that $G({\vb r})\geq{\vb r}^\top{\vb r}\geq\mathcal{V}({\vb r})$. Setting ${\vb r}_0={\vb e}_2$ in \eqref{uni-bound}, we thus obtain, for any protocol and any $\tau$,
\begin{equation}
    \frac{\Tkin_\tau}{T} = \mathcal{J}(\bar u;{\vb e}_2)\geq \mathcal{V}({\vb e}_2) = \msf{K}_{22} = \frac{g(g+2)}{(g+1)^2},
\end{equation}
which is \eqref{no-go-thm}.

\end{document}